\documentclass[aps,prl,reprint,superscriptaddress,nofootinbib,floatfix]{revtex4-2}

\usepackage{amsmath,amssymb,bm,comment}
\usepackage{graphicx}
\usepackage{xcolor}

\usepackage[colorlinks=true,allcolors=blue]{hyperref}
\usepackage{cleveref}

\usepackage{todonotes}

\usepackage{soul}

\crefname{section}{Sec.}{Secs.}
\crefname{subsection}{Sec.}{Secs.}
\crefname{subsubsection}{Sec.}{Secs.}

\Crefname{section}{Section}{Sections}
\Crefname{subsection}{Section}{Sections}
\Crefname{subsubsection}{Section}{Sections}

\makeatletter
\AtBeginDocument{%

  \def\@hangfrom@section#1#2#3{\@hangfrom{#1#2}#3}%
  \def\@hangfroms@section#1#2{#1#2}%

  \def\section{%
    \@startsection{section}{1}{\z@}%
    {0.8cm plus 0.3cm minus 0.2cm}%
    {0.5cm plus 0.1cm minus 0.1cm}%
    {\normalfont\normalsize\bfseries\centering}%
  }%

  \def\subsection{%
    \@startsection{subsection}{2}{\z@}%
    {0.5cm plus 0.2cm minus 0.1cm}%
    {0.3cm plus 0.1cm minus 0.1cm}%
    {\normalfont\small\bfseries\centering}%
  }%

  \renewcommand{\p@subsection}{}%
  \renewcommand{\p@subsubsection}{}%
}
\makeatother

\begin{document}

\title{A Non-Abelian QCD Axion and CP-violating Cosmic Ribbons
}

\author{Isabel Garcia Garcia}
\affiliation{Department of Physics, University of Washington,
Seattle, WA 98195, USA}

\author{John March-Russell}
\affiliation{Rudolf Peierls Centre for Theoretical Physics,
University of Oxford, Parks Road, Oxford OX1 3PU,
United Kingdom}
\affiliation{Abdus Salam International Centre for Theoretical Physics,
Strada Costiera 11, 34151, Trieste, Italy}

\author{Rudin Petrossian-Byrne}
\affiliation{SISSA, Via Bonomea 265, 34136 Trieste, Italy}
\affiliation{INFN, Sezione di Trieste,
Via Valerio 2, I-34127 Trieste, Italy}
% Add the remaining authors and affiliations here.

\begin{abstract}
We explore consequences of a QCD axion whose field space is part of a larger manifold characterised by non-Abelian isometries, focusing in particular on the qualitatively different spectrum of topological defects. We consider the simplest realisation, where the axion is the azimuthal angle of an $S^2$ of (pseudo-)Nambu--Goldstone bosons. Cosmic strings of the same winding come in two species, distinguished by whether their core resolves the north or south pole of the $S^2$. Depending on the UV completion, north and south strings either recombine through global monopole junctions or bind into stable dipolar strings, which we call \emph{cosmic ribbons}. Inside the ribbons, the QCD axion is pinned near the top of its potential, resulting in order-one values of the strong CP angle and locally modified nuclear physics over a width that can far exceed nuclear scales. Moreover, the two sub-cores carry counter-propagating fermion zero modes, allowing them to sustain currents with no net charge and realise a form of `dipole' superconductivity. With no net axion winding, ribbons do not bound domain walls, and can therefore survive the QCD phase transition and persist until the present day.

\end{abstract}

\maketitle

%\tableofcontents
%%%% here is table of contents without page numbers %%%%%%
\begingroup
\makeatletter
\def\set@tocdim@pagenum#1#2{\setbox#1=\hbox{}}
\makeatother
\tableofcontents
\endgroup

%%%%%%%%%%%%%%%%%%%%%%%%%%%%%%%%%%%%%%%%%%%%
\section{Introduction}
%%%%%%%%%%%%%%%%%%%%%%%%%%%%%%%%%%%%%%%%%%%%
The QCD axion solution to the strong CP problem supplements the Standard Model (SM) with a light pseudoscalar field $a$ coupled to the topological charge density of QCD~\cite{Peccei:1977hh,Weinberg:1977ma,Wilczek:1977pj}. The axion is assumed to be the pseudo-Nambu--Goldstone boson of a spontaneously broken global $U(1)_\text{PQ}$ symmetry. Its field space is therefore a circle, $a/f_a \in [0, 2\pi)$, which allows for cosmic string solutions around which the axion winds. The string core, however, cannot be resolved within the axion EFT and is only understood within a given UV completion. Arguably the simplest resolution involves a complex scalar whose phase is the axion and whose modulus vanishes at the core, restoring $U(1)_{\rm PQ}$, as in the KSVZ model~\cite{Kim_KSVZ_1979,SVZ_of_KSVZ_1980}. 

These cosmic strings play a central role in the `post-inflationary' scenario for axion cosmology, in which the early Universe reaches temperatures high enough to restore $U(1)_\text{PQ}$, and strings are produced at the subsequent phase transition~\cite{Kibble:1976sj,Zurek:1996sj}. Crucially, the network's subsequent evolution washes out initial conditions, leading to a predictive, as well as signal-rich phenomenology (see e.g. refs.~\cite{Agrawal:2019lkr,Gorghetto:2020qws,Gorghetto:2021fsn,Gorghetto:2022ikz,Pierobon:2023ozb,Saikawa:2024bta,Kim:2024wku,Benabou:2024msj,Gorghetto:2024vnp,Gorghetto:2026ksr} for recent developments). In the conventional post-inflationary scenario with domain wall number one, the network ultimately disappears around the QCD phase transition: once the axion potential becomes important, strings become the boundaries of domain walls and their tension causes the collapse of the string--wall network.

The simple complex scalar is far from the only possible UV completion of the QCD axion.
Well-known alternatives include composite axion
models~\cite{Kim:1984pt,Choi:1985cb,Randall:1992ut,Redi:2016esr,Lillard:2018fdt,Gavela:2018paw,Contino:2021ayn},
as well as higher-dimensional constructions~\cite{Witten:1984dg,Arkani-Hamed:2003xts,Choi:2003wr,Flacke:2006ad,Reece:2025thc},
notably those motivated by the string-theory
axiverse~\cite{Arvanitaki:2009fg,Svrcek:2006yi,Acharya:2010zx,Cicoli:2012sz}.
Recent related developments include the reconciliation of higher-dimensional axions with a calculable post-inflationary scenario~\cite{Petrossian-Byrne:2025mto,Loladze:2025uvf,Petrossian-Byrne:2026zwll,Craig:2026dcb} and broader efforts towards cosmologically viable axion UV completions~\cite{Lu:2023ayc,Azatov:2025mep,Banks:2026yhy,DiLuzio:2026vhj,Hor:2026eyx}.
All these implementations differ considerably in how the axion arises and how its cosmic strings are resolved, but typically, at scales well below $f_a$,
the QCD axion parametrises an isolated $S^1$.
Partly motivated by the traditional axiverse paradigm, the phenomenology of multiple light axions has also been widely studied, but under the same assumption: additional axion-like particles (ALPs) are typically taken to live on independent circles, so that the full field space constitutes a torus with Abelian isometries. In particular, each axion carries its own winding number and independent species of axion strings.

Here we explore a qualitatively different possibility: a QCD axion whose
field space is part of a larger vacuum manifold with non-Abelian isometries.
Traditional composite axion models share this feature in spirit, but the
accompanying pseudo-Nambu--Goldstone bosons typically carry colour and
thus acquire masses suppressed only by loop factors relative to $f_a$
(now set by the confinement scale of the new strong dynamics).
What's more, the coset is typically very large
(e.g.~already $SU(4)$ in~\cite{Kim:1984pt}).
Non-Abelian axions need not be composite.
Here we instead adopt a bottom-up approach and allow for natural large
hierarchies between the scales of explicit symmetry breaking and the
cutoff of the pseudo-Nambu--Goldstone boson EFT.

We focus on the simplest example, introduced in \cref{sec:A_non-Abelian_QCD_axion}, in which the QCD axion is the azimuthal angle of an $S^2$ of (pseudo-)Nambu--Goldstone bosons. Even this minimal setting leads to a qualitatively different structure of cosmic strings, as developed in \cref{sec:QCD_axion_strings}. A string of given winding can unwind at either pole of the $S^2$, so that there are two species of strings --- north and south --- distinguished by a topological charge associated with the string core. This contrasts with toroidal axion models, where all topological charges are determined by far-field windings. Importantly, how these two species interact with each other depends on the UV completion: they either reconnect via global monopole junctions or bind into a new stable defect, which, when stabilised at a finite north--south separation, we call a \emph{cosmic ribbon}. We present explicit UV completions realising each case.

The cosmic ribbon is one of the main highlights of this work, and we study its properties in detail in \cref{sec:A_cosmic_ribbon}. Being built from a north and a south string of opposite winding, it acts as a QCD axion dipole: far from the ribbon, the windings of its constituents cancel, leaving a dipolar axion profile, while across its interior the axion is forced to explore the top of its QCD-induced potential. Remarkably, the ribbon width can be parametrically larger than the inverse cutoff of the EFT and exceed nuclear scales. Cosmic ribbons thus harbour extended regions of space featuring an $\mathcal{O}(1)$ CP-violating QCD vacuum angle and locally modified nuclear physics.
Moreover, in contrast to conventional strings, cosmic ribbons can support counter-propagating chiral fermion zero modes localised on their two sub-cores, giving rise to a form of dipole superconductivity in which a net current can flow without a net electric charge.

In \cref{sec:cosmology} we provide a preliminary discussion of the cosmological dynamics of both classes of UV completions, including relics associated with the new particle content. We highlight that, because of their vanishing net axion winding, cosmic ribbons do not bound QCD domain walls. In the post-inflationary scenario, ribbons can thus survive the QCD phase transition and persist until the present day, constituting a striking cosmological relic.

%%%%%%%%%%%%%%%%%%%%%%%%%%%%%%%%%%%%%%%%%%%%
\section{A Non-Abelian QCD Axion}
\label{sec:A_non-Abelian_QCD_axion}
\begin{figure}[t]
    \centering
    \includegraphics{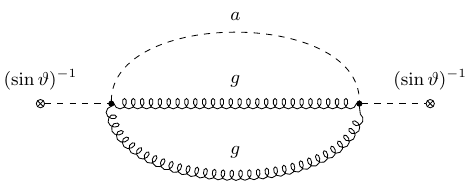}
    \caption{Leading UV-divergent, two-loop contribution to $V_\vartheta$, arising from two insertions of the anomaly coupling in \cref{eq:anomalyterm}.}
    \label{fig:sunset}
\end{figure}

%%%%%%%%%%%%%%%%%%%%%%%%%%%%%%%%%%%%%%%%%%%%
We begin our discussion in the IR, with an EFT of two Nambu--Goldstone bosons parametrising an $S^2$. Two particularly convenient descriptions are a constrained Cartesian real 3-vector field $n_i$ satisfying $\bm n^2=1$, or polar and azimuthal angles $(\vartheta, \varphi)$:
\begin{equation}
{\cal L}_{\rm IR}\supset \frac{v^2}{2}(\partial_\mu\bm n)^2  = \frac{v^2}{2} (\partial \vartheta)^2 + \frac{v^2}{2} \sin^2(\vartheta) (\partial \varphi)^2 \, ,
\label{eq:nEFT}
\end{equation}
with $\vartheta \in [0,\pi]$ and $\varphi \in [0, 2\pi)$, and $v$ is a mass scale setting the radius of the $S^2$ corresponding to a putative scale of spontaneous symmetry breaking. The EFT has a naive strong-coupling scale $\Lambda_{\rm sc}\sim4\pi v$, although new degrees of freedom may of course enter at parametrically lower energies. The isometry group of the $S^2$ is $O(3)$, and one of its generators must be identified with $U(1)_\text{PQ}$ of the QCD axion. For convenience, we choose coordinates identifying this direction with the azimuthal coordinate $\varphi$. To be the QCD axion, $\varphi$ must couple to the QCD topological density,
\begin{equation}
{\cal L}_{\rm IR} \supset \frac{\alpha_s}{4\pi} \varphi {\rm Tr} \left(G_{\mu\nu} {\tilde G}^{\mu\nu} \right)\, .
\label{eq:anomalyterm}
\end{equation}
Thus, for a fixed background polar angle $\vartheta_0$, the canonically normalised axion is $a=f_a \varphi$ with decay constant
\begin{equation} \label{eq:fa}
    f_a = v \sin \vartheta_0 \, .
\end{equation}
The inclusion of \cref{eq:anomalyterm} has two important consequences. First, it reduces the NDA strong-coupling scale to $\Lambda_{\rm sc} \sim 4\pi v \sin \vartheta_0$. In particular, notice that the EFT breaks down near the poles. In UV completions where \cref{eq:anomalyterm} arises from integrating out heavy coloured fermions, as we consider in later sections, this breakdown signals that the fermions become massless.
Second, it necessarily breaks $O(3)$ explicitly down to $U(1)_\text{PQ} \times \mathbb{Z}_2$, where the remaining $\mathbb{Z}_2$ factor is a hemisphere parity symmetry, acting as $\vartheta \rightarrow \pi - \vartheta$, that exchanges north and south poles. It therefore lifts the polar direction, generating a $\vartheta$-dependent potential, $V_\vartheta$, that deforms the $S^2$. This potential is, however, UV sensitive, as can be seen from the leading UV divergent 2-loop contribution in \cref{fig:sunset}. Thus $V_{\vartheta}$ needs matching to a UV theory, a simple example of which we discuss next.
%%%%%%%%%%%%%%%%%%%%%%%%%%%%%%%
%%%%%%%%%%%%%%%%%%%%%%%%%%%%%%%

%%%%%%%%%%%%%%%%%%%%%%%%%%%%%%%%%%%%%%%%%%%%
\subsection{First UV completion: the linear sigma model}
\label{sec:First_UV_completion}
%%%%%%%%%%%%%%%%%%%%%%%%%%%%%%%%%%%%%%%%%%%%
The simplest UV completion of the $S^2$ EFT is a linear sigma model of a real scalar triplet $\Phi$ of $O(3)$,
\begin{align}
   {\cal L}_{\rm UV} \supset  {1 \over 2}(\partial_\mu \Phi)^2 - \lambda(\Phi^2 - v^2)^2 \, .
   \label{eq:FirstUVcompletion}
\end{align}
The vacuum manifold is the $S^2$ parametrised by $\Phi_i = v\,n_i$, with a radial mode of mass $m_\rho^2 = 8\lambda v^2$. The anomaly term \cref{eq:anomalyterm} can be generated by introducing coloured fermions in the fundamental of $SU(3)_c$ (\emph{\`a la} KSVZ). A simple realisation features a single Yukawa coupling,
\begin{equation}
    \begin{split}
    {\cal L}_{\rm UV} &\supset y (\Phi_1 + i\Phi_2) \bar\psi_L\psi_R + \text{h.c.} \\
    &= y v \sin\vartheta  e^{i\varphi} \bar\psi_L\psi_R + \text{h.c.}
    \end{split}
    \label{eq:Simplest_Yukawa}
\end{equation}
The fermion mass $M_f = yv\sin\vartheta$ vanishes at the poles, consistent with the expected breakdown of the EFT. 
As anticipated, this coupling breaks $SO(3)\to U(1)_{\rm PQ}$ explicitly and generates a perturbative contribution to $V_\vartheta$, while the hemisphere $\mathbb{Z}_2$ symmetry, acting as $\vartheta \rightarrow \pi - \vartheta$ (equivalently $\Phi_3 \rightarrow - \Phi_3$), remains exact. In this particular UV implementation the breaking is hard and the contribution from a $\psi_{L,R}$ loop is quadratically divergent (same as for the overall scale $v$), giving $\delta V_{\vartheta} \sim 3y^2 v^2\Lambda_{\rm UV}^2 \cos^2 \vartheta / (8\pi^2)$, where $\Lambda_{\rm UV}$ is a UV cutoff parametrising the divergence, so that a light $\vartheta$ needs a small Yukawa. More complicated fermion sectors, with an example described in Appendix~\ref{app:SoftVtheta}, can soften the divergence and lead to a lower natural scale for $V_{\rm \vartheta}$. In any case, we stress that although $\vartheta$ is a pseudo-Nambu--Goldstone boson, it is not an axion-like particle: its shift symmetry is broken explicitly and perturbatively, by the same couplings that generate the QCD anomaly, rather than only by non-perturbative effects. We shall see that it nonetheless plays a striking role in the phenomenology of the QCD axion.

%%%%%%%%%%%%%%%%%%%%%%%%%%%%%%%%%%%%%%%%%%%%
\subsection{Varieties of $\vartheta$ potentials}

\begin{figure}[t]
    \centering
    \includegraphics[width=0.45\textwidth]{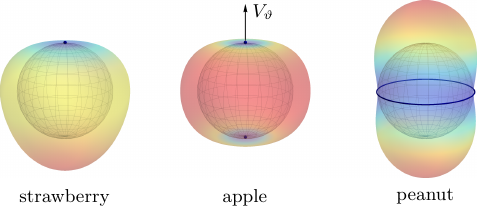}
    \caption{Schematic form of the possible types of potentials for the polar angle $\vartheta$ on the $S^2$. $V_\vartheta$ is measured radially, with vacuum loci highlighted in black. The strawberry ({\bf left}) and apple ({\bf centre}) potentials have vacua at the poles, leaving $U(1)_\text{PQ}$ linearly realised. The peanut potential ({\bf right}) has a vacuum circle at the equator (in the case of an exact $\mathbb{Z}_2$ $\vartheta\to \pi-\vartheta$ exchange symmetry, as assumed in the figure) which spontaneously breaks $U(1)_\text{PQ}$. The azimuthal angle parametrising this circle is the QCD axion.}
    \label{fig:fruits}
\end{figure}

Different forms of the potential $V_\vartheta$ lead to different physics. Most importantly, the vacuum locus can consist of either isolated points at one or both poles, $\vartheta = 0,\pi$, or of one or more circles at fixed polar angle $\vartheta_0\in(0,\pi)$.
We call a potential with a unique vacuum at one pole a \emph{strawberry} potential, and one with (possibly degenerate) minima at both poles an \emph{apple} potential. Schematically, these can be parametrised by contributions of the form $V_\vartheta = -\mu^3\Phi_3$ and $V_\vartheta = -\mu^2\Phi_3^2/2$ respectively, with $\mu > 0$ (see \cref{fig:fruits}). In both cases, $U(1)_\text{PQ}$ remains linearly realised. The strong CP problem is then solved by a massless coloured fermion rather than an axion, which is phenomenologically excluded.

Of greater interest is a vacuum locus $S^1$, which spontaneously breaks $U(1)_{\rm PQ}$ and gives rise to the QCD axion. The simplest example is the \emph{peanut} potential, e.g.~$V_\vartheta = \mu^2\Phi_3^2/2$ with $\mu^2>0$, with its vacuum at the equator and maxima at the poles, as depicted in \cref{fig:fruits}. It preserves the hemisphere $\mathbb{Z}_2$ symmetry under which north and south poles are exchanged. More generally, allowing for a $\mathbb{Z}_2$-breaking term linear in $\Phi_3$ (i.e.~of the strawberry kind), we can parametrise the potential within the EFT as
\begin{equation}
V_\vartheta = \frac{\mu^2v^2}{2}\left(\cos\vartheta - c_0\right)^2 ; \qquad c_0\equiv\cos\vartheta_0,
\label{eq:Vtheta}
\end{equation}
where $c_0$ specifies the amount of $\mathbb{Z}_2$ breaking and sets the polar angle of the vacuum $S^1$. At tree-level, the propagating polar mode has mass
\begin{align}
    m_\vartheta^2 = \mu^2 \sin^2\vartheta_0 \, .
    \label{eq:Theta_mass_formula}
\end{align}
In the simple fermion implementation of \cref{eq:Simplest_Yukawa}, radiative contributions imply a natural value $m_\vartheta\gtrsim \sqrt{3}M_f\Lambda_{\rm UV}/(2\pi v)$ up to $\mathcal{O}(1)$ factors. Other fermion couplings that generate \cref{eq:anomalyterm} can soften the UV sensitivity to logarithmic, as in the UV completion of  \cref{sec:CP1_UV_completion} and the examples of Appendix~\ref{app:SoftVtheta}, and the naturalness requirement then becomes $m_\vartheta\gtrsim M_f^2/ (4 \pi v)\sqrt{\log(\Lambda_{\rm UV}/M_f)}$. Either way, a light polar mode favours light
coloured fermions. Throughout, we work in the regime $m_a\ll m_\vartheta\ll v$, in which $V_\vartheta$ is a small perturbation on the $S^2$.
%%%%%%%%%%%%%%%%%%%%%%%%%%%%%%%
%%%%%%%%%%%%%%%%%%%%%%%%%%%%%%%

The nature of $V_\vartheta$ also profoundly affects the type of defects in the theory. In the limit $V_\vartheta \rightarrow 0$, the $S^2$ supports global monopoles, characterised by maps with non-trivial $\pi_2$ that wrap the $S^2$ vacuum manifold around a celestial sphere. Their core cannot be resolved within the EFT. In the $O(3)$ completion it is resolved by restoring the full symmetry, $\langle\Phi\rangle = 0$. What happens to this solution once $V_\vartheta$ is turned on depends on the type of potential. In what follows, we focus on peanut potentials, which give rise to a viable QCD axion.

%%%%%%%%%%%%%%%%%%%%%%%%%%%%%%%%%%%%%%%%%%%%
%%%%%%%%%%%%%%%%%%%%%%%%%%%%%%%%%%%%%%%%%%%%
\section{QCD Axion Strings}
\label{sec:QCD_axion_strings}
%%%%%%%%%%%%%%%%%%%%%%%%%%%%%%%%%%%%%%%%%%%%
%%%%%%%%%%%%%%%%%%%%%%%%%%%%%%%%%%%%%%%%%%%%

The QCD axion string is defined by its winding of the $S^1$ vacuum locus on the $S^2$. However, the non-Abelian nature of the field space means that winding does not imply a unique core. There are two species of core, depending on whether the winding is unwound at the north or the south pole. The core is therefore resolved within the $S^2$ EFT itself, with the polar angle playing the role of the radial mode, provided the core size $\sim m_\vartheta^{-1}$ is large compared to the cutoff length of the $S^2$ EFT (e.g. $m_\rho^{-1}$ in the linear sigma model UV completion above).

Using cylindrical spatial coordinates $(r, \phi)$, the static configurations share $\varphi = \phi$ (for unit winding), while the polar profile $\vartheta(r)$ interpolates between the vacuum $\vartheta(\infty)=\vartheta_0$, and $\vartheta(0)=0$ for a north (N-)string and $\vartheta(0)=\pi$ for a south (S-)string respectively. A simple variational ansatz gives the tensions\footnote{Our ansatz sets $\vartheta=\vartheta_0$ outside a region of radius $r_\text{N,S}$, and minimises the two-derivative gradient energy within that region: this gives the profile $\tan(\vartheta/2)=\tan(\vartheta_0/2)\,(r/r_\text{N,S})^{\pm1}$ for $r<r_\text{N,S}$. The radii $r_\text{N,S}$ are then determined by minimising the total tension.}
\begin{align}
    \mathcal{E}_\text{N,S} \simeq 2\pi v^2(1\mp c_0) + \pi f_a^2\left[ \log\frac{L}{r_\text{N,S}} + \frac{1}{2}\right]\, ,
\end{align}
where the three contributions arise from core gradients, far-field gradients and the polar potential $V_\vartheta$ respectively, and $L$ is a physical IR cutoff scale. In the $\mathbb{Z}_2$-symmetric case, $c_0 = 0$, the two strings have identical tensions, as well as core radii $r_\text{N,S} \sim m_\vartheta^{-1}$. The core gradient contribution differs from that of an Abelian axion string. It is set by the area of target space swept by the core: the cap of the $S^2$ between the vacuum $S^1$ and the corresponding pole, giving $2\pi v^2(1\mp c_0)$, whereas the core of an Abelian string sweeps a disc, giving $\pi v^2$. For $c_0>0$ the vacuum $S^1$ moves towards the north pole: the N-string sweeps a smaller cap and becomes lighter, with a larger core, while the S-string becomes heavier, with a smaller core. For small to moderate $c_0$, $r_\text{N,S} \simeq 2.1(1 \pm 0.7c_0) m_\vartheta^{-1}$, where $m_\vartheta$ depends on $c_0$ through \cref{eq:Theta_mass_formula}.\footnote{In the limit $c_0\to1$, the N-string becomes indistinguishable from an ordinary Abelian global string, while the S-string tension approaches $4\pi v^2$. However, the core size of the S-string tends to zero, eventually exiting the regime of validity of the EFT. Its existence and stability then depend on the UV completion.}  Analogous vortices, including the case of broken $\mathbb Z_2$, have been studied in easy-plane ferromagnets~\cite{IvanovWysin2002}.

%%%%%%%%%%%%%%%%%%%%%%%%%%%%%%%%%%%%%%%%%%%%
\subsection{Monopole junctions}

\begin{figure}[!t]
    \centering
    \includegraphics{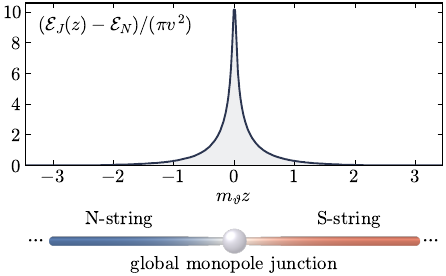}
    \caption{Monopole junction between an N-string and an S-string, in the $\mathbb{Z}_2$-symmetric case. Plot shows excess string tension, $\mathcal{E}_J(z)-\mathcal{E}_N$, as a function of the distance $z$ from the junction. Near the junction the profile follows that of a global monopole, with a logarithmic peak regulated at $|z|\sim m_\rho^{-1}$ by the radial mode of the $O(3)$ completion (here $m_\rho/m_\vartheta \sim 100$).}
    \label{fig:junction}
\end{figure}

The N- and S-strings can be joined by a defect that, close to the junction, has the form of a global monopole. Over a region of size $\sim m_\vartheta^{-1}$ from the junction it can be approximated by the usual, spherically symmetric hedgehog configuration $n_i = \hat{r}^i$. However, the core of this object cannot be resolved within the EFT, and its existence and properties depend on the UV completion. In the sigma model UV-completion of \cref{sec:First_UV_completion}, the core is resolved by $\langle \Phi \rangle\to 0$ on scales $\sim m_\rho^{-1}$. What is its effect on the string tension?  In the $\mathbb{Z}_2$ symmetric case, $c_0=0$, the local tension of a hybrid N-S string at a distance $z$ from the monopole junction, $\mathcal E_J(z)$, exceeds that of the N- (or S-)string. At intermediate distances $m_\rho^{-1} \ll |z| \ll m_\vartheta^{-1}$ we find that $\mathcal E_J(z)$ has a dominant log behaviour $ \simeq 2\pi v^2 \log (m_\vartheta |z|)^{-1}$,
so the excess grows towards the junction centre, as illustrated in \cref{fig:junction}. This divergence is regulated by a UV cutoff, which in this case is set by the mass of the radial mode. On the other hand, for $|z| \gg m_\vartheta^{-1}$ the excess decays as $e^{-2 m_\vartheta |z|}$.  In fact, the logarithmic singularity  is integrable, and the leading contribution to the excess mass of the junction is determined entirely within the EFT.  We find
\begin{equation} 
    M_J\equiv\int_{-\infty}^{+\infty} dz \big[\mathcal E_{J}(z)-\mathcal E_N\big] \simeq 0.57 \frac{4\pi v^2}{m_\vartheta} \, ,
\end{equation}
up to corrections suppressed by $m_\vartheta / m_\rho$, where the coefficient was derived numerically.  Similar junctions between strings and global monopoles in $O(N)$ models were studied in~\cite{Eto:2023gfn}.

%%%%%%%%%%%%%%%%%%%%%%%%%%%%%%%
%%%%%%%%%%%%%%%%%%%%%%%%%%%%%%%

As $c_0$ increases, the tensions split, with $\mathcal{E}_S>\mathcal{E}_N$, so that S-strings become metastable. An S-string cannot, however, continuously deform into an N-string within the EFT, since moving its core from one pole to the other requires passing through a monopole configuration. Instead, it decays through the nucleation of a global monopole--antimonopole pair on the string, which then travel in opposite directions, converting S-string to N-string. For mild $\mathbb Z_2$ breaking, $c_0 \ll 1$, the decay rate is exponentially suppressed, $\Gamma \propto e^{-\pi M_J^2/\Delta\mathcal E}$, with $\Delta\mathcal E\equiv\mathcal E_S-\mathcal E_N\simeq4\pi v^2c_0$. Parametrically, the exponent is $\pi M_J^2/\Delta\mathcal E\sim10\,v^2/(c_0m_\vartheta^2)\gg1$, which is well within the validity of the semiclassical expansion.

%%%%%%%%%%%%%%%%%%%%%%%%%%%%%%%%%%%%%%%%%%%%
\subsection{North--South string interactions}

\begin{figure}[!t]
    \centering
    \includegraphics{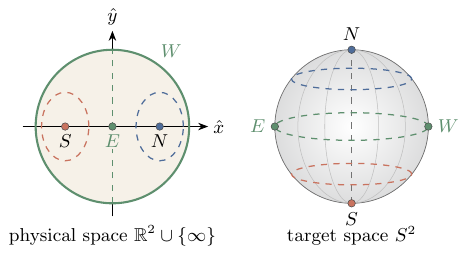}
    \caption{A north and a south string of opposite axion winding together form a configuration that wraps the entire $S^2$ once. {\bf Left:} the transverse plane, compactified by adding the point at infinity, with the N and S cores (blue, red). The point at infinity maps to the vacuum $W$, and the midpoint between the cores to the antipodal point $E$. The $\hat y$ axis maps to the equator, and small loops around each core (dashed) map to circles of latitude near the corresponding pole. {\bf Right:} the image of these loci on the target space $S^2$. The map has unit degree, $\pi_2(S^2)=\mathbb Z$, and is given explicitly by \cref{eq:nNS}.}
    \label{fig:Pi2MapBabyLump}
\end{figure}

N- and S-string interactions within their own species will not differ much from their Abelian counterparts. In particular, oppositely wound string segments attract and can annihilate with each other. N- and S-strings with opposite winding also attract at large core separations, but it is less obvious what happens when the cores meet. It is useful to reduce the problem by one dimension and focus on the approach of N- and S-vortices, or equivalently, perfectly parallel strings. The far-field QCD axion winding is cancelled, so far away the system can relax to a single point in the vacuum. The plane can then be compactified, $\mathbb{R}^2 \cup\{\infty\}\simeq S^2$, and the energy of the configuration becomes localised to the cores. These, however, cannot overlap within the EFT, as the polar angle is forced to interpolate between north and south poles along any line connecting the cores. In fact, together the two hemisphere cores form a configuration that wraps the entire $S^2$ over the transverse plane, as illustrated in \cref{fig:Pi2MapBabyLump}. It therefore carries an integer topological charge, conserved within the EFT, associated with the second homotopy group of the target space, $\pi_2(S^2)=\mathbb{Z}$.\footnote{Although both are classified by $\pi_2(S^2)$, this defect is distinct from a global monopole. The former is a map from the (compactified) transverse plane to the vacuum $S^2$, whereas the latter is a map from a celestial sphere to the same vacuum manifold.}  This topological defect is the well-known Belavin--Polyakov (BP) lump of the $O(3)$ non-linear sigma model~\cite{Polyakov:1975yp}. More explicitly, in the $\mathbb{Z}_2$-symmetric case and choosing the vacuum at $\boldsymbol n=(1,0,0)$, in terms of polar coordinates $(r,\phi)$ centred midway between the two cores, the profile is
\begin{equation} \label{eq:nNS}
    \boldsymbol n_{\rm N^+S^-}=
    \frac{1}{4r^2+d^2}
    \left(4r^2-d^2,\,4dr\sin\phi,\,4dr\cos\phi\right) \, ,
\end{equation}
where the north and south cores are located at
$(x,y)=(d/2,0)$ and $(-d/2,0)$, respectively,
so that $d$ is the separation between the two cores. Eq.~(\ref{eq:nNS}) is a good description of the physical configuration for $r\lesssim m_{\vartheta}^{-1}$.
%%%%%%%%%%%%%%%%%%%%%%%%%%%%%%%
%%%%%%%%%%%%%%%%%%%%%%%%%%%%%%%

The reader might expect a strong repulsive force between the cores due to field gradients, but this is not so. The two-derivative energy is invariant under rescalings in two spatial dimensions. Indeed, the lump saturates the topological bound, with tension $4\pi v^2$ for any size, which is thus a flat modulus at leading order. Subleading effects break the degeneracy. The potential $V_\vartheta$, which we assume to be a small perturbation compared to the scale $v$, introduces a potential for the size modulus that scales as $d^2$, so the lump wants to shrink. Its fate thus necessarily becomes sensitive to the UV completion. While still in the EFT, this can be captured through the effect of higher-derivative operators, which become important due to the large gradients. There are two independent four-derivative terms,
\begin{align} \label{eq:quarticterms}
\begin{split}
    \mathcal{L}_\text{IR} \supset \frac{v^2}{4} \left[ \right.
    & c_1\left(\partial_\mu \mathbf{n}\cdot\partial^\mu \mathbf{n}\right)^2 \\
    & \left. + c_2\left(\partial_\mu \mathbf{n}\cdot\partial_\nu \mathbf{n}\right) \left(\partial^\mu \mathbf{n}\cdot\partial^\nu \mathbf{n}\right) \right] \, .
\end{split}
\end{align}
Both give a contribution to the lump energy scaling as $1/d^2$. Evaluating these and the potential contribution on the lump profile, we find the tension as a function of core separation $d$ to be
\begin{equation}
    \mathcal{E}_{\text{N}^\pm \text{S}^\mp}\simeq 4\pi v^2 \left[ 1-\frac{8(2c_1+c_2)}{3d^2} - \frac{m_\vartheta^2d^2}{8} \log (m_\vartheta d)\right] \, ,
    \label{eq:NS_potential} 
\end{equation}
which is valid provided $\sqrt{|2c_1+c_2|} \ll d \ll m_\vartheta^{-1}$. The log piece arises from the $1/r$ fall-off of $n_3$ in the lump profile, which is cut off at distances $\sim m_\vartheta^{-1}$. For $c_0\ll1$, $\mathbb{Z}_2$-breaking effects shift the vacuum and give $\mathcal{O}(c_0^2)$ corrections to  \cref{eq:NS_potential}. The scaling with $d$, and hence our conclusions below, are unchanged.

What happens dynamically is sensitive to the overall sign of the four-derivative contributions. If $2c_1+c_2 >0$, the core will continue to shrink and eventually exit the EFT completely. This is the case, for example, when matching to the UV completion of  \cref{sec:First_UV_completion}, where integrating out the radial mode gives $c_2=0$ and $c_1=2/m_\rho^2$. Once in this UV theory, the lump's topological charge can be destroyed at the symmetry-restoration point and N- and S-vortices can annihilate with each other. In 3+1 dimensions, N- and S-strings will collide at a point, and only there is the UV explored. The corresponding process is the creation of a pair of global monopole junctions, which allows the strings to recombine into a pair of hybrid N-S strings, as in panel (i) of \cref{fig:NS_to_junctions_or_ribbon}. The opposite sign, $2c_1+c_2<0$, instead leads to a stable bound state, to which we now turn.

%%%%%%%%%%%%%%%%%%%%%%%%%%%%%%%
\section{A cosmic ribbon}
\label{sec:A_cosmic_ribbon}
%%%%%%%%%%%%%%%%%%%%%%%%%%%%%%%

If $2c_1+c_2<0$, the four-derivative terms resist further collapse and can stabilise the separation between the north and south cores within the EFT. In $3+1$ dimensions, the result is a north and a south string bound at a fixed separation $d$. The new object has a dipole-like QCD axion profile in the transverse plane with, we emphasise, no net far-field axion winding. Moreover, the configuration spontaneously breaks rotational symmetry in the transverse plane. We call this object a \emph{cosmic ribbon}, to emphasise its non-zero width along the direction connecting north and south sub-cores.\footnote{We note that an object like our  cosmic ribbon also emerges in a very different UV model \cite{Lee:2025zpn} as further discussed in \cref{sec:Conclusions}.}

The underlying soliton structures have been discovered previously in other contexts. The stabilisation of BP lumps through the competition between a potential and four-derivative terms has long been studied in $(2+1)$-dimensional baby Skyrme models (see e.g.~ref.~\cite{Piette:1994ug}), traditionally with potentials of the strawberry or apple type (see \cref{fig:fruits}). The two-constituent structure described here has instead been studied in models with an `easy-plane' potential~\cite{Jaykka:2010bq,Kobayashi:2013aja}, corresponding to our peanut potential in the $\mathbb{Z}_2$-symmetric limit.

Before discussing a second UV completion that gives $2c_1+c_2<0$, we study the ribbon within the EFT. It is useful to define a new scale $\Lambda_4 \equiv |2 c_1 + c_2|^{-1/2}$, corresponding to the scale suppressing the effect of the four-derivative operators on the ribbon configuration. Minimising \cref{eq:NS_potential} with respect to $d$ gives, to leading-logarithmic accuracy,
\begin{equation}
    d \simeq \frac{1}{\sqrt{m_\vartheta \Lambda_4}} \left(\frac{128}{3 \log\left(\Lambda_4/m_\vartheta\right)}\right)^{1/4} \, .
    \label{eq:skyrme_radius}
\end{equation}
Thus, up to a log, $d$ is stabilised at a
scale which is parametrically the geometric mean between $m_\vartheta$ and the putative cutoff scale $\Lambda_4$, $d \sim (m_\vartheta \Lambda_4)^{-1/2}$. Thus if $m_\vartheta \ll \Lambda_4$, the ribbon width is reliably determined within the EFT.
Finally, plugging \cref{eq:skyrme_radius} back into \cref{eq:NS_potential}, we find that the corresponding tension is given by
\begin{equation}
    \mathcal E_{\rm ribbon}\simeq4\pi v^2\left[1+\frac{m_\vartheta}{\Lambda_4}\left(\frac{2}{3}\log\frac{\Lambda_4}{m_\vartheta}\right)^{1/2}\,\right] \, ,
    \label{eq:skyrme_tension_min}
\end{equation}
which is dominated by the two-derivative contribution $4\pi v^2$ in the same regime. Importantly, unlike that of an isolated N- or S-string, the ribbon tension carries no logarithmic IR divergence.

%%%%%%%%%%%%%%%%%%%%%%%%%%%%%%
\emph{\textbf{Twisted loops.}}
Since the ribbon spontaneously breaks rotations about the string axis, there is an
additional Nambu--Goldstone mode on the ribbon worldsheet. This mode can wind along a closed loop of cosmic ribbon, endowing it with a topological charge, which cannot be destroyed within the regime of validity of the EFT. This raises the phenomenologically interesting possibility of stable twisted ribbon loops.\footnote{Viewed as a whole, the twisted ribbon loop is a Hopfion: a localised configuration whose charge under $\pi_3(S^2)=\mathbb Z$ is the linking number of the north and south sub-cores. For a non-planar loop, the linking number is the sum of the so-called `twist' and `writhe' of the ribbon, and only their sum is a conserved topological invariant (see e.g.~\cite{Dennis_2005}).}

The charge prevents a twisted loop from unwinding, but not from shrinking, and whether it can be stabilised against collapse is a separate, UV-sensitive question. For topological charges of order unity, one expects collapse to proceed down to scales of order the cutoff, where the derivative expansion breaks down and the charge might be destroyed, depending on the UV completion. For large twist numbers, the associated gradient energy may instead resist the contraction of the loop at large radii, as argued in~\cite{Gorsky:2013doa,Sheu:2026tca}. However, stability against general three-dimensional deformations has not been established. Our own preliminary numerical investigations suggest an instability towards non-planar deformations. A dedicated study will be presented elsewhere.

%%%%%%%%%%%%%%%%%%%%%%%%%%%%%%%%%%%%%%%%
\subsection{QCD axion core and dipole}
\label{sec:core_and_dipole}

\begin{figure}[!t]
    \centering
    \includegraphics[width=\columnwidth]{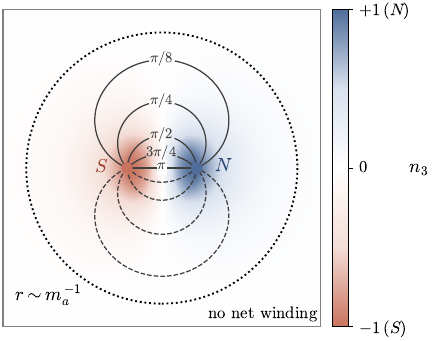}
    \caption{Schematic QCD axion dipole field of a cosmic ribbon. Lines are contours of constant $\bar\theta$ (solid positive, dashed negative), with $\bar\theta=\pi$ on the segment between the sub-cores, separated by a distance $d$. The opposite windings of the two sub-cores cancel and the axion has no far-field winding. On scales larger than $m_a^{-1}$ (dotted circle) $\bar\theta$ converges exponentially to its vacuum zero value. 
     Shading shows the polar component $n_3$ of $\boldsymbol n$, localised around the north and south cores.
     Scales are not to proportion: in practice $d \ll m_a^{-1}$.
    }
    \label{fig:skyrme_dipole}
\end{figure}

A particularly striking property of the ribbon is that the QCD axion is forced to explore its entire periodic domain. In complex coordinates $z=x+iy$, \cref{eq:nNS} gives 
\begin{align}
  \begin{split}
  \label{eq:axion_core_profile}
        {a/f_a}&=\arg(n_1+in_2) \\
    &=\arg\left(z-{d/ 2}\right)-\arg \left(z+{d/ 2}\right) \, .
  \end{split}
\end{align}
This provides an approximate description of the axion profile for $r=|z|\lesssim m_a^{-1}$. At distances larger than $m_a^{-1}$, the asymptotic axion profile is exponentially suppressed due to its QCD-generated potential. 
The effective strong CP angle $\bar\theta=a/f_a$ thus winds once around each core, with contours of constant $\bar\theta$ forming circles through both cores, as illustrated in \cref{fig:skyrme_dipole}. In particular, on the segment joining the north and south cores the axion sits near the maximum of its QCD potential, $\bar \theta = \pi$, and the surrounding region features $\mathcal{O}(1)$, CP-violating values of $\bar\theta$. 
Note that because $\Lambda_4, m_\vartheta \gg m_a$, the ribbon width satisfies $m_a d \ll 1$, and the axion potential does not meaningfully back-react on the ribbon. 

Turning to interactions with SM matter, if the characteristic size of the core is larger than a fermi, nuclear physics can locally be understood in terms of an approximately homogeneous nonzero  CP-violating $\bar\theta$ background. For example, near the centre of the ribbon, where $\bar\theta\simeq\pi$, nucleon masses are reduced by approximately 5\% (or $\sim 45$ MeV per nucleon), while the pion mass reduces by roughly 40\% \cite{Ubaldi:2008nf,Lee:2020tmi}. Nuclear forces and binding energies are consequently substantially modified~\cite{Kumamoto:2024wjd}. In the opposite regime of ribbons narrower than a fermi, $d \ll 1$~fm, the interactions of SM matter with the core are instead controlled by the large QCD axion gradients $\nabla a\sim \pi f_a/d$. After a chiral rotation on the SM quarks, the axion-derivative-sensitive part of $(a/f_a) G \tilde{G}$ can be rewritten as $(\partial_\mu\bar\theta) \bar \psi\gamma^\mu\gamma_5 \psi$, which is independent of $f_a$. This leads to quark-ribbon cross-sections per unit string length   suppressed by $d^2$ for thin string cores ($d \ll 1$~fm). 

%%%%%%%%%%%%%%%%%%%%%%%%%%%%%%%
%%%%%%%%%%%%%%%%%%%%%%%%%%%%%%%

Moving away from the core, a characteristic axion dipole field persists until the QCD potential becomes relevant at distances of order $m_a^{-1}$, 
\begin{equation}
    \frac{a}{f_a}\simeq\frac{d}{r}\sin\phi \, ,
    \qquad d\ll r\lesssim m_a^{-1} \, ,
    \label{eq:axion_dipole}
\end{equation}
as also illustrated in \cref{fig:skyrme_dipole}.
% Unlike the winding field of an ordinary axion string, which persists to arbitrarily large distances, the dipole field falls off as a power law, already 
Because of the axion dipole field and the reduction of nucleon masses at nonzero $\bar{\theta}$, the ribbon attracts and can trap ordinary matter through a potential that does not depend on $f_a$.

In summary, cosmic ribbons moving through SM matter could plausibly  give rise to striking signals, through both CP-violating and CP-conserving elastic and inelastic processes. Their detailed study is, however, beyond the scope of this work, and we will return to this in a future study.

%%%%%%%%%%%%%%%%%%%%%%%%%%%%%%%
\begin{figure}[!t]
    \centering
    \includegraphics{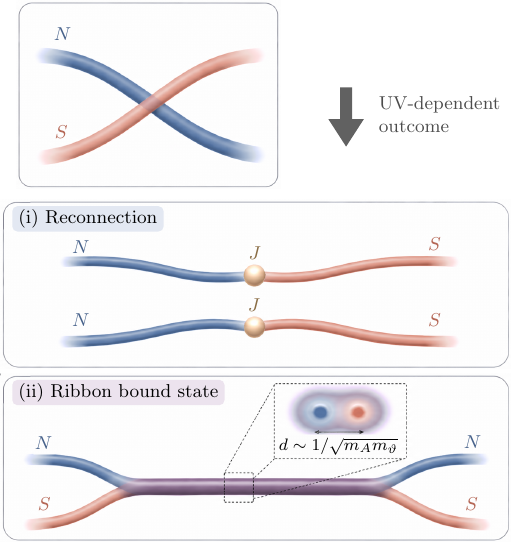}
    \caption{The fate of North and South string crossings is sensitive to the UV completion of the $S^2$ EFT. Reconnection of the strings requires the formation of a pair of global monopole junctions (panel (i)). This occurs, for example, in the linear sigma model UV completion. Alternatively, the two form a bound state, which can be stabilised within the EFT into a dipole structure we call a cosmic ribbon (panel (ii)), as in the $CP^1$ UV completion in the regime where $m_\vartheta < m_A < m_{\rho'}$. The width of the ribbon $d$ is given  parametrically in the figure up to logarithmic corrections (see \cref{eq:d_in_the_UV}).}
    \label{fig:NS_to_junctions_or_ribbon}
\end{figure}
%%%%%%%%%%%%%%%%%%%%%%%%%%%%%%%

%%%%%%%%%%%%%%%%%%%%%%%%%%%%%%%
\subsection{A $CP^1$ UV completion of the ribbon}
\label{sec:CP1_UV_completion}

We now describe a second example of a UV completion of the $S^2$ EFT, one that can match onto the four-derivative terms of \cref{eq:quarticterms} with the combination $2c_1+c_2<0$ that ensures the existence of a stable ribbon. This arises naturally if the scalars giving rise to the $S^2$ are charged under a gauge $U(1)_X$ factor that is spontaneously broken. Let $Z=(Z_1,Z_2)^T$ be a complex scalar doublet carrying unit $U(1)_X$ charge, and 
\begin{align}
    {\cal L}'_{\rm UV} \supset D_\mu Z^\dagger D^\mu Z -  \lambda'(Z^\dagger Z-2v^2)^2 \, , 
    \label{eq:Lag_UV_CP1}
\end{align} 
with $D_\mu Z=(\partial_\mu-igA_\mu)Z$, where $g$ refers to the $U(1)_X$ coupling, and the prime is simply to distinguish this UV completion from the first one in \cref{eq:FirstUVcompletion}. The symmetry breaking gives rise to an $S^3$ scalar vacuum manifold defined by $Z^\dagger Z = 2v^2$, but the overall phase of $Z$ is eaten, giving the $U(1)_X$ vector a tree-level mass $m_A=2gv$. The physical vacuum manifold is thus $S^3/U(1) \simeq CP^1 \simeq S^2$, parametrised by $\bm n=Z^\dagger\bm\sigma Z/(2v^2)$, with $\bm\sigma$ the Pauli matrices. 
Integrating out the massive vector and radial mode at tree level generates the four-derivative terms in \cref{eq:quarticterms}, with $c_1=1/(2m_{\rho'}^2)-1/m_A^2$ and $c_2=1/m_A^2$. The combination relevant for the ribbon is therefore $\Lambda_4^{-2} = |2c_1 + c_2|=1/m_A^2-1/m_{\rho'}^2$ and the condition for stabilisation within the EFT is simply $m_A^2 < m_{\rho'}^2$. For simplicity, we work from now on in the limit $m_A^2 \ll m_{\rho'}^2 $, where $\Lambda_4\simeq m_A$. The peanut potential and a soft breaking of the $\mathbb Z_2$ hemisphere symmetry can be introduced through the following terms 
\begin{equation}
    {\cal L}'_{\rm UV} \supset - \frac{\mu^2}{8v^2} (Z^\dagger\sigma_3 Z-2v^2 c_0)^2 \, ,
\end{equation}
which reproduces the angular potential \cref{eq:Vtheta} on the vacuum manifold, where $Z^\dagger\sigma_3Z=2v^2\cos\vartheta$. For $c_0=0$, the hemisphere $\mathbb Z_2$ symmetry is realised as $Z\to\sigma_1 Z^*$, $A_\mu\to-A_\mu$.

\emph{\textbf{Magnetic structure of the strings.}}
The nature of north and south strings and the stabilisation of the ribbon have a simple interpretation in terms of the UV degrees of freedom. The scalar minimum is conveniently parametrised in terms of angular field coordinates as
\begin{equation}
    Z=\sqrt{2}v
    \begin{pmatrix}
        \cos(\vartheta/2)e^{i\alpha_1}\\
        \sin(\vartheta/2)e^{i\alpha_2}
    \end{pmatrix} \, ,
    \qquad
    \varphi=\alpha_2-\alpha_1 \, ,
\end{equation}
where $\vartheta$ becomes the polar angle on the physical $S^2$ and $\varphi$ the gauge invariant azimuthal angle. In this embedding, an N-string of positive QCD axion winding corresponds to $(\alpha_1,\alpha_2)=(0,\phi)$, while an S-string of negative winding corresponds to $(\alpha_1,\alpha_2)=(\phi,0)$. The full solutions necessarily excite the gauge field too, which minimises the scalar gradient energy at large distances by approaching 
\begin{equation}
    gA_\mu \simeq \cos^2(\vartheta/2)\partial_\mu\alpha_1 + \sin^2(\vartheta/2)\partial_\mu\alpha_2 \, .
\end{equation}
Evaluating this on the vacuum, where $\vartheta = \vartheta_0$, shows that, from the UV point of view, N and S strings contain magnetic fluxes $\mathcal F_\text{N,S}=(1\mp c_0)\pi/g$ respectively. When combined to form a ribbon, their QCD axion windings cancel and their magnetic fluxes add. The ribbon therefore carries one full quantum of magnetic flux, $2\pi/g$. It is this that provides the resistance to collapse. The ribbon is not a metastable state, but the lightest configuration with unit magnetic flux and no net axion winding, the conservation of which guarantees its stability. The magnetic energy of the configuration increases $\propto 1/(g^2d^2)$, precisely reproducing the vector contribution to the stabilising four-derivative term in the EFT. By the explicit balance of magnetic field energy and potential terms, we can understand the stabilised ribbon width from the UV perspective,
\begin{equation}
    d \simeq \frac{1}{\sqrt{m_A m_\vartheta}} \left(\frac{128}{3\log(m_A/m_\vartheta)}\right)^{1/4} \, ,
    \label{eq:d_in_the_UV}
\end{equation}
in agreement with \cref{eq:skyrme_radius} after substituting $\Lambda_4 = m_A$.
In different contexts, fractional-flux vortices of this kind, and their integer-flux composites, have been studied in multicomponent superconductors~\cite{Babaev:2001hv}, while their stabilisation at finite separation in the gauged $CP^1$ model was analysed in~\cite{Eto:2016mqc}.

%%%%%%%%%%%%%%%%%%%%%%%%%%%%%%%%%%%%%%%
\emph{\textbf{The light-vector limit.}}
Having specified a UV completion, we can also explore the  hierarchy $m_A \ll m_\vartheta$, where the vector can no longer be integrated out, and the nature of the EFT relevant for the cosmic ribbon is changed. This limit is of particular phenomenological interest, as it allows for much wider cosmic ribbons. The individual north and south cores are now resolved on scales $\sim m_\vartheta^{-1}$, while their magnetic flux extends over a much larger region of size $\sim m_A^{-1}$.
Despite the very different internal structure and stabilisation mechanism, the ribbon width therefore retains the same parametric dependence on the two mass scales, $d\sim (m_A m_\vartheta)^{-1/2}$, but without the logarithmic correction of \cref{eq:d_in_the_UV}.
The tension, on the other hand, is logarithmically enhanced,
\begin{equation}
    \mathcal{E}_{\rm ribbon}\simeq
    4\pi v^2\left[\log\frac{m_\vartheta}{m_A}
    +\mathcal{O}(1)\right] \, ,
%    \quad (m_A\ll m_\vartheta) \, .
\end{equation}  
since the ribbon now behaves as a unit-flux vortex whose gradient energy grows logarithmically from $m_\vartheta^{-1}$ out to $m_A^{-1}$. These results hold as long as $m_A\gg m_a$. For vector masses comparable to or below the axion mass, the QCD potential can no longer be neglected in determining the ribbon structure. 
In the extreme limit $g\rightarrow 0$, the IR effective theory becomes that of an $S^3$ (pseudo)-Nambu--Goldstone manifold, swapping the $U(1)_X$ gauge field for an extra axion. This theory also possesses a rich structure of cosmic defects, including a ribbon. 
A detailed study of the $S^3$ non-Abelian axion case (and related light-vector regime of the $CP^1$ model) will appear separately~\cite{S3Axion}.

\emph{\textbf{Absence of global monopoles.}}
An important difference with respect to the $O(3)$ UV completion of \cref{sec:First_UV_completion} is that a global monopole in the $S^2$ EFT necessarily carries magnetic charge in the $CP^1$ model. On a sufficiently large sphere surrounding a would-be monopole we have
\begin{equation}
    \int_{S^2}F=\frac{2\pi}{g}Q \, ,
    \label{eq:CP1_monopoles_need_magnetic_charge}
\end{equation}
where $F$ is the $U(1)_X$ field strength and $Q$ is the winding number of the map from the celestial sphere to the target $S^2$. A nontrivial winding therefore requires a magnetic monopole, which is absent in the minimal UV theory. Consequently, N- and S-strings cannot be joined by global monopole junctions, nor can ribbons terminate. (Equivalently, an N- and an S-string of the same axion winding differ in flux by $2\pi/g$, so a junction between them would require the existence of a $U(1)_X$ gauge monopole.) In a further UV completion containing magnetic monopoles, as in many extensions of the SM, these processes can become possible but are naturally exponentially suppressed.

\emph{\textbf{The QCD anomaly.}}
To implement the QCD anomaly in a simple way, we introduce two species of Dirac fermions $P,Q$ in the fundamental representation of $SU(3)_c$, with Yukawa couplings to the scalar sector
\begin{equation}
    \mathcal{L}'_{\rm UV} \supset
    -y_Q Z_1\overline Q_L Q_R
    -y_P Z_2^*\overline P_L P_R+\mathrm{h.c.}
    \label{eq:PQYukawas}
\end{equation}
The resulting $U(1)_{\rm PQ}$ symmetry associated with azimuthal rotations has the required QCD anomaly, with domain wall number $N_{\rm DW}=1$. Several anomaly-free $U(1)_X$ charge assignments are possible. A convenient choice is $(Q_L,Q_R,P_L,P_R)=(1,0,0,1)$.
In the limit $y_Q=y_P$, the hemisphere $\mathbb Z_2$ symmetry then acts on the exotic fermions as $Q\leftrightarrow P^c$, accompanied by charge conjugation of the gluon fields.

%%%%%%%%%%%%%%%%%%%%%%%%%%%%%%%%%%%%%%%%%%%%%
\emph{\textbf{Naturalness and the ribbon width.}}
As before, the Yukawa couplings necessary to generate the anomaly explicitly break the isometries of the $S^2$. However, for $y_Q=y_P\equiv y'$, the hemisphere $\mathbb Z_2$ symmetry is preserved, and the quadratic divergence in the one-loop effective potential is independent of $\vartheta$. The angular potential is therefore only logarithmically UV sensitive in this minimal implementation. The fermion radiative corrections generate a peanut potential $\simeq3M_f^4/(4\pi^2)\log(\Lambda_\text{UV}/M_f)\cos^2\vartheta$, in terms of the fermion masses $M_f=y'v$ at the equator. This induces a natural lower bound on the polar mass
\begin{align}
    m_\vartheta \gtrsim 5 \, {\rm MeV}
    \left(\frac{10^9 \, {\rm GeV}}{f_a}\right)
    \left(\frac{M_{f}}{2 \, {\rm TeV}}\right)^2 
    \left( \ell  \over 13 \right)^{1/2} \, ,
    \label{eq:natural_theta_mass}
\end{align}
where $\ell \equiv \log({\Lambda_\text{UV} / M_f})$ and we have used $\Lambda_\text{UV} \sim f_a$.
Here and throughout the paper, we have normalised the new colour-charged fermion masses to roughly the lightest scale allowed by current collider constraints~\cite{CMS:2024bni}. In the KSVZ model, heavy coloured fermions induce a hierarchy problem for the Higgs mass, which can be tuned away without other physical effects.\footnote{A 10\% tuning bound for the Higgs-sector mass-squared parameter requires KSVZ-like fermions to have mass $M_f \lesssim 20\,{\rm TeV}$ \cite{Farina:2013mla}.} Here, however, the same mass controls $m_\vartheta$ and thus also, along with $m_A$, the width of our ribbon. Taking the vector mass down to the edge of validity of the light-vector regime, $m_A\sim m_a$, with $m_\vartheta$ saturating the naturalness bound \cref{eq:natural_theta_mass}, the cosmic ribbon width can be as large as
\begin{equation}
    d_{\rm max}\sim 10^6\,{\rm fm} \left(\frac{f_a}{10^{9}\,{\rm GeV}}\right) \left(\frac{2\, {\rm TeV}}{M_f}\right) \, ,
\end{equation}
up to mild logarithmic corrections. Such a ribbon is a high-tension object, $\mathcal E_{\rm ribbon}\simeq 4\pi f_a^2\log(m_\vartheta/m_a) \gtrsim ( 10^{10} \, {\rm GeV} )^2$, whose QCD-modifying interior is nonetheless of atomic size.

%%%%%%%%%%%%%%%%%%%%%%%%%%%%%%%%%%%%%%%%%%%%%%%%%%
\subsection{Fermion zero modes and dipole superconductivity}
\label{sec:fermionzeromodes}

As suggested already within the EFT, and confirmed in the UV completions studied, new QCD-charged fermions become massless at the poles of the $S^2$, and hence at the centre of north and south strings. By the index theorem, each unit-winding axion string supports one chiral fermion zero mode per colour~\cite{Jackiw:1981ee,Weinberg:1981eu,Callan:1984sa}. If electrically charged, these modes allow axion strings to support superconducting currents~\cite{Witten:1984eb,Lazarides:1984zq,Kaplan:1987kh,
Fukuda:2020kym,Agrawal:2020euj}.

What is peculiar to the ribbon is the double-wire structure of its core. North and south strings of the same axion winding support modes of the same chirality. The ribbon, however, is composed of oppositely wound strings and therefore supports counter-propagating chiral modes on its two sub-cores. A longitudinal electromotive force can excite particles moving in one direction on one sub-core and antiparticles moving in the opposite direction on the other. For fermions carrying electric charges of equal magnitude, the induced currents add while the charge densities cancel. The ribbon can thus sustain large electric currents without acquiring a net line charge, its transverse electric field being that of a dipole rather than a monopole. We refer to this phenomenon as dipole superconductivity. The presence of modes of opposite chirality, however, allows for the possibility of their pairing into massive worldsheet fermions, which can suppress the excitation of currents. As we now show, for sufficiently heavy fermions this mass can be exponentially suppressed.

\emph{\textbf{Localisation of the zero modes.}}
In our $CP^1$ UV completion, the masses of the $P$ and $Q$ fermions vanish at the north and south poles respectively, so that the two sub-cores support modes of different fermion species. Neglecting gauge-field corrections, the radial wavefunction of an isolated string zero mode behaves as $\psi_0(r)\propto\exp[-\int_0^r dr'\,M(\vartheta(r'))]$, where $M(\vartheta)$ is the field-dependent fermion mass, with $M(\vartheta_0)=M_f$ in the vacuum. For $M_f\gg m_\vartheta$, the fermion mass grows approximately linearly over the support of the wavefunction, giving a Gaussian profile with characteristic radius $R_f\sim 1/\sqrt{M_f m_\vartheta}$.

In the ribbon, for $m_A\gg m_\vartheta$, the scalar profiles are substantially modified relative to those of isolated strings, varying instead on the scale of the ribbon width $d\sim(m_A m_\vartheta)^{-1/2}$, up to logarithmic
corrections. For sufficiently localised modes, we thus find
\begin{equation}
    R_f^{\rm ribbon}\sim
    \begin{cases}
        \dfrac{1}{\sqrt{M_f}(m_A m_\vartheta)^{1/4}},
        &m_A\gg m_\vartheta,\\[8pt]
        \dfrac{1}{\sqrt{M_fm_\vartheta}},
        &m_A\ll m_\vartheta,
    \end{cases}
\end{equation}
where the two expressions hold for $M_f d \gg 1$ and $M_f \gg m_\vartheta$, respectively. In the latter regime, the scalar profiles near the sub-cores resemble those of isolated strings.

\emph{\textbf{Worldsheet mass.}}
Unlike on isolated axion strings, the zero modes on the ribbon are not protected by the index theorem, since the total axion winding around the ribbon vanishes. For the Yukawa interactions considered above, the two fermion species do not mix and the modes remain massless. However, consistent with $U(1)_X$, $U(1)_{\rm PQ}$ and the hemisphere $\mathbb{Z}_2$ symmetry, we can introduce an off-diagonal mass term $m_{\rm od}\overline P_L Q_R+\mathrm{h.c.}$ For well-separated fermion wavefunctions ($M_fd\gg1$), the resulting worldsheet mass is exponentially suppressed by their overlap, $m_{\rm ws}\sim m_{\rm od}\exp[-\mathcal O(1)M_fd]$, where we have treated $m_{\rm od}\ll M_f$ perturbatively. In phenomenologically viable implementations, in which the exotic fermions mix with SM fermions to allow for their decay (see \cref{sec:CP1_cosmology}), the zero modes can acquire admixtures of lighter SM fermions, modifying their localisation and overlap. The worldsheet mass is then model dependent, but can remain very small.

%%%%%%%%%%%%%%%%%%%%%%%%%%%%%%%%%%%%%%%%%%%%%%%%%%%%%%%%%%%%%%%%%%%%%%%
%%%%%%%%%%%%%%%%%%%%%%%%%%%%%%%%%%%%%%%%%%%%%%%%%%%%%%%%%%%%%%%%%%%%%%%
\section{Cosmology}
\label{sec:cosmology}
%%%%%%%%%%%%%%%%%%%%%%%%%%%%%%%%%%%%%%%%%%%%%%%%%%%%%%%%%%%%%%%%%%%%%%%
%%%%%%%%%%%%%%%%%%%%%%%%%%%%%%%%%%%%%%%%%%%%%%%%%%%%%%%%%%%%%%%%%%%%%%%
QCD axion defects can be copiously produced in the early Universe, most straightforwardly if temperatures during reheating were high enough to restore $U(1)_{\rm PQ}$ (or, more generally in our case, the full non-Abelian symmetry), so that QCD axion cosmic strings are formed in the ensuing symmetry-breaking phase transition. This is the `post-inflationary' scenario.

The details of the phase transition and early network evolution are highly model dependent. This is true even for Abelian models, but further possibilities arise in our context. For instance, depending on the temperature dependence of $V_\vartheta$, $U(1)_{\rm PQ}$ may be restored within the $S^2$ description, with the vacuum at one or both poles. For large $\mathbb{Z}_2$ breaking, a strawberry-to-peanut transition (recall \cref{fig:fruits}) could recover a conventional single-species network, while an apple-to-peanut transition would produce N- and S-strings in proportion to the initial north and south domains. Junctions or ribbons would form only later, when N- and S-strings collide. More generally, the full non-Abelian symmetry is restored and all defects can be produced directly.

In what follows, we assume that an interacting network with fully percolated populations of both north and south strings is established. As in conventional networks with a single species of axion strings~\cite{Gorghetto:2018myk,Gorghetto:2020qws}, one may then expect the network to approach a quasi-scaling attractor, with an approximately constant number of strings per Hubble volume, up to logarithmic corrections.

As discussed  above, the interactions between north and south strings, and hence the nature of the resulting network, depend on the UV completion. Two qualitatively different classes of networks are possible, exemplified by the cases studied here: a `necklace' network of north and south strings connected by global monopole junctions, or networks featuring a third species, which here takes the form of a cosmic ribbon.\footnote{
This third species need
not have the properties of a ribbon. For example, in the
$CP^1$ UV completion of \cref{sec:CP1_UV_completion}, but with the opposite mass hierarchy
$m_{\rho'}<m_A$, the third species is instead
the well-studied Abrikosov--Nielsen--Olesen-like semi-local string  with the full $SU(2)$
symmetry restored at its core~\cite{Abrikosov:1956sx,Nielsen:1973cs,Vachaspati:1991dz,Hindmarsh:1991jq}. Unlike the ribbon case ($m_A < m_{\rho'}$), this string is not dipolar, instead being rotationally symmetric, and has no QCD axion profile.
}

Understanding the detailed dynamics of either type of network requires dedicated numerical simulations, as will establishing whether the resulting predictions for the QCD axion dark matter abundance and other phenomenological signatures differ from those of conventional single-string networks. Both are beyond the scope of this initial work. A robust qualitative conclusion for the second class, however, is that cosmic ribbons can survive the QCD phase transition and persist until the present day, in stark contrast to conventional QCD axion defects, 
and have novel, and possibly large, interactions with SM matter.

The UV completions presented here also contain new degrees of freedom, some of which are stable in the minimal models considered. In the post-inflationary scenario, these are typically  thermally populated and thus acquire large relic abundances which are cosmologically unacceptable if stability is exact. 
Problematic relics due to the new coloured fermions
($\psi$ in \cref{sec:First_UV_completion} and $P,Q$ in \cref{sec:CP1_UV_completion})
are familiar already in the standard Abelian KSVZ model and simple solutions are well known (see e.g. Ref.~\cite{DiLuzio:2016sbl}), as we will review.
The polar angle presents a tougher challenge, more characteristic of our setup. 
It carries the hemisphere $\mathbb{Z}_2$ charge which is conserved for $c_0=0$. Even if $c_0 \neq 0$, its decay is suppressed by $1/v^2$. This poses a non-trivial constraint as typically its thermal abundance freezes out while still relativistic, which threatens either overclosure or dark radiation constraints from its decay products. 
Details are highly dependent on the UV completion and parameters therein. In general, this constraint translates to a lower bound on $m_\vartheta$, or can be circumvented by introducing additional interactions allowing $\vartheta$ to dominantly decay to the SM products. 

We now discuss the two UV completions in turn.

%%%%%%%%%%%%%%%%%%%%%%%%%%%%%%%%%%%%%%%%%%%%%%%%%%%%%%
%%%%%%%%%%%%%%%%%%% O(3) cosmology %%%%%%%%%%%%%%%%%%%
%%%%%%%%%%%%%%%%%%%%%%%%%%%%%%%%%%%%%%%%%%%%%%%%%%%%%%
\subsection{Of the linear sigma model (junctions)}
\label{sec:linear_sigma_cosmology}
%%%%%%%%%%%%%%%%%%%%%%%%%%%%%%%%%%%%%%%%%%%%%%%%%%%%%%

We first consider the class of models where north and south strings recombine via global monopole junctions, as illustrated in panel (i) of \cref{fig:NS_to_junctions_or_ribbon}. The junction cores are resolved in the UV theory, the simplest example being the linear sigma model of \cref{sec:First_UV_completion}, in which no north-south bound state exists. The resulting cosmological network thus consists of north and south axion strings connected by monopole junctions, like beads on necklaces. Real-time simulations in flat space for the $\mathbb{Z}_2$-symmetric case observed the formation of such a network and the survival of junctions~\cite{Eto:2023gfn}, but to our knowledge its cosmological evolution has not been investigated. Field theory simulations exist for `gauged necklaces' \cite{Hindmarsh:2016dha,Hindmarsh:2018zch}, but it is difficult to judge a priori which lessons are transferable.

We note that if the full $O(3)$ symmetry is spontaneously broken at the phase transition and initially $m_\vartheta\ll H$, the angular potential is dynamically negligible. An initial population of global monopoles is produced, which then evolve towards their own characteristic quasi-scaling regime~\cite{Lopez-Eiguren:2017dmc,Nakano:2026zme}, before the string cores start to be resolved at $H\sim m_\vartheta$. 

Although the junctions are massive, $M_J\sim v^2/m_\vartheta$, we expect the network to become string-dominated and approach a quasi-scaling regime, similar to ordinary global-string networks. For an average separation $d_J$ between junctions, their relative contribution to the network energy is $M_J/(\mathcal{E}_N d_J)\sim[\log(m_\vartheta/H) m_\vartheta d_J]^{-1} \ll 1$, provided the junctions are well separated, $m_\vartheta d_J\gg1$. Nevertheless, junctions could plausibly modify the network dynamics on sub-horizon scales, and affect its overall scaling parameters and emission spectra. In practice, the evolution of the comoving junction density $n_J=R(t)/d_J$, where $R(t)$ is the scale factor, is not at all obvious. In particular, it is a priori unclear whether it approaches a universal scaling attractor or retains memory of the initial conditions. We briefly discuss the competing dynamical processes in Appendix~\ref{app:junction_dynamics}, leaving their quantitative investigation to a separate dedicated numerical study.

If $\mathbb{Z}_2$ is broken and there is a bias $ c_0>0$, junctions will on average be driven towards the higher-tension S-string, converting it into an N-string. The relevant force is parametrically $F_J\sim c_0v^2$, giving an acceleration $a_J\sim c_0m_\vartheta$. A naive criterion for the efficient removal of the S-string population is that junctions are accelerated to relativistic speeds within a Hubble time, $c_0 m_\vartheta \gtrsim H$. During radiation domination, this would correspond to a naive temperature when S-strings are eaten
\begin{equation}
T_{\rm eat}\simeq 1\,{\rm GeV}
\left(\frac{ c_0}{10^{-18}}\right)^{1/2}
\left(\frac{m_\vartheta}{1\,{\rm GeV}}\right)^{1/2}
\left(\frac{g_*}{60}\right)^{-1/4}.
\label{eq:south_devoured}
\end{equation}
Thus, naively, even a very small N--S bias may cause junctions to sweep away S-strings well before the final stages of the network evolution, when the final QCD axion dark matter abundance is dominantly set. Eq.~(\ref{eq:south_devoured}) and its underlying criterion can, however, be questioned, as it neglects all stochastic dynamics and possible frictional forces, that could dominate over such a tiny bias.

%%%%%%%%%%%%%%%%%%%%%%%%%%%%%%%%%%%%%%%%%%%%%%%%%%%%%%%
\paragraph{\textbf{Sigma model relics.}}
%%%%%%%%%%%%%%%%%%%%%%%%%%%%%%%%%%%%%%%%%%%%%%%%%%%%%%%
The new coloured fermion ($\psi$ in \cref{sec:First_UV_completion}) can be made unstable by giving it additional SM interactions. For example, one simple implementation assigns $\psi$ the quantum numbers of a down-type quark, $(\mathbf{3},\mathbf{1})_{-1/3}$, and introduces the Higgs Yukawa interaction $\kappa \bar q_L H \psi_R+\mathrm{h.c.}$
This permits decays into SM quarks and Higgs bosons with rate $\Gamma_\psi \simeq \kappa^2 M_f/(16\pi)$ and lifetime
\begin{equation}
   \tau_\psi \simeq 1.6\times10^{-14} \, {\rm s} \left(\frac{10^{-6}}{\kappa}\right)^2 \left(\frac{2 \, {\rm TeV}}{M_f}\right) \, .
\label{eq:psi_lifetime}
\end{equation}
The polar angle carries the hemisphere $\mathbb{Z}_2$ charge and is stable in the symmetric limit $c_0=0$. Within the model described, when $c_0\neq0$ it can decay to axions via the $\mathbb{Z}_2$-breaking vertex $\mathcal{L}_{\rm IR}\supset c_0 \vartheta(\partial a)^2/\sin(\vartheta_0)$, with decay rate $\Gamma_{\vartheta\to aa}
= c_0^2 m_\vartheta^3/(32\pi f_a^2)$ and lifetime
\begin{equation}
\tau_\vartheta\simeq 7 \times 10^{-3} \, {\rm s}
\left(\frac{f_a}{10^9\,{\rm GeV}}\right)^2
\left(\frac{0.1}{c_0}\right)^2
\left(\frac{1\,{\rm GeV}}{m_\vartheta}\right)^3 \, .
\label{eq:s_to_2_axions_lifetime}
\end{equation}
This creates a tension with the estimate \cref{eq:south_devoured}: a bias large enough for $\vartheta$ to decay before BBN, $c_0 \sim 0.1$, removes S-strings almost immediately after they form ($T_{\rm eat} \sim 10^8$ GeV for $m_\vartheta \sim 1$~GeV), so that the network quickly converges to one of N-strings only.
Avoiding this tension requires a different decay channel. An attractive possibility is to allow the polar angle to decay directly into SM particles by assigning them $\mathbb{Z}_2$ charges. For example, we can assign opposite $Z_2$ parities to different lepton generations and introduce a new vector-like charged lepton $E$, with interactions
\begin{equation}
    \Delta\mathcal L\supset -M_E \bar E_L E_R -\lambda_E \bar L_e H E_R -\kappa_E \Phi_3\bar E_L\mu_R +\mathrm{h.c.}
\label{eq:polar_lepton_decay}
\end{equation}
These preserve the hemisphere $\mathbb{Z}_2$ symmetry and allow $\vartheta \rightarrow e^\pm \mu^\mp$ without an N--S tension difference. The symmetry is broken by neutrino mixing, but the induced bias can be negligible, as discussed in Appendix~\ref{app:polar_decay}.

%%%%%%%%%%%%%%%%%%%%%%%%%%%%%%%%%%%%%%%%%%%%%%%%%%%%%%
%%%%%%%%%%%%%%%%%%% CP1 cosmology %%%%%%%%%%%%%%%%%%%%
%%%%%%%%%%%%%%%%%%%%%%%%%%%%%%%%%%%%%%%%%%%%%%%%%%%%%%
\subsection{Of the $CP^1$ model (ribbons)}
\label{sec:CP1_cosmology}

In this class of models, N- and S-strings of opposite winding bind into cosmic ribbons, whose properties were discussed in \cref{sec:A_cosmic_ribbon}. The cosmological network thus consists of three species interacting via the three-vertex illustrated in panel (ii) of \cref{fig:NS_to_junctions_or_ribbon}. Ribbons could form both directly from nontrivial configurations of the gauge--Higgs fields during the phase transition and through subsequent encounters between north and south strings.

Cosmological simulations of defects in the gauged $CP^1$ model have predominantly focused on the regime $m_{\rho'} < m_A$, where the object carrying magnetic flux is the conventional Abrikosov--Nielsen--Olesen-like semi-local string~\cite{Abrikosov:1956sx,Nielsen:1973cs,Vachaspati:1991dz,Hindmarsh:1991jq}, with $SU(2)$ restored at its core \cite{Achucarro:1998ux,Achucarro:2005vpt}. In the opposite regime  $m_A < m_{\rho'}$ of interest here, strings tend to expand and are stabilised at finite width by the polar potential \cite{Eto:2016mqc}. The formation and cosmological evolution of such
networks remain largely unexplored.

When the Hubble rate becomes comparable to the temperature-dependent QCD axion mass, $H\sim m_a(T)$, roughly around $T\sim{\rm GeV}$, domain walls attached to unpaired strings become resolved and drive the subsequent network evolution. They pull oppositely wound strings of the same species together, leading to annihilation, while also bringing oppositely wound N- and S-strings towards each other, which can bind into ribbons. Since ribbons carry no net axion winding, they do not bound domain walls and can survive the QCD crossover, even in the presence of an N--S  bias.

%%%%%%%%%%%%%%%%%%
%%%%%%%%%%%%%%%%%%
In contrast to the linear sigma model, the minimal $CP^1$ completion contains no global monopoles: any such configuration would carry magnetic charge under $U(1)_X$, for which the theory contains no sources. N- and S-strings therefore cannot recombine, and ribbons cannot terminate. Magnetic monopoles may nonetheless exist in a further UV completion, for instance as 't Hooft-Polyakov monopoles of a larger gauge group broken at a much higher scale. Provided this scale lies above the maximum temperature reached after inflation, such monopoles are not produced thermally. They could still be produced in string collisions or nucleated in pairs along a ribbon, but both processes are exponentially suppressed by the large monopole mass.

%%%%%%%%%%%%
%%%%%%%%%%%%
Cosmic ribbons can thus persist until the present day, constituting a striking relic of the post-inflationary QCD axion scenario. 
Cosmological constraints and present day astrophysical manifestations are highly dependent on 
their abundance, the reliable calculation of which poses a significant challenge. 
If the ribbon network approaches a familiar scaling regime, one might expect a few long (Hubble-length) strings per Hubble patch. Logarithmic corrections to scaling could increase this by a factor of $\mathcal{O}\left(10 - 100\right)$.
The present abundance of ribbons may instead be dominated by sub-horizon loops. This is especially likely if they are long-lived due to twist charges
as discussed in \cref{sec:A_cosmic_ribbon}, or stabilised by dipole-superconductor currents as in \cref{sec:fermionzeromodes}.
An interesting further  possibility is the formation of molecule-like bound states of cosmic ribbons due to their dipolar interactions, analogous to the multi-soliton configurations found in easy-plane baby Skyrme models~\cite{Jaykka:2010bq,Kobayashi:2013aja}.

Determining the abundance and scaling behaviour of cosmic ribbons in the late Universe, and hence the prospects for their detection, is an important open question. 

%%%%%%%%%%%%%%%%%%%%%%%%%%%%%%%%%%%%%%%%%%%%%%%%%%%%%%%
\paragraph{$\mathbf{CP^1}$ \textbf{relics.}}
%%%%%%%%%%%%%%%%%%%%%%%%%%%%%%%%%%%%%%%%%%%%%%%%%%%%%%%
When the QCD anomaly is implemented via \cref{eq:PQYukawas}, the fermion sector has two separately conserved fermion numbers, one for $P$ and one for $Q$. The off-diagonal mass term $m_{\rm od}\overline P_L Q_R$ introduced in \cref{sec:fermionzeromodes} breaks these to their diagonal subgroup. The heavier mass eigenstate can then decay into the lighter one by emitting an axion, a polar scalar or a vector, whenever kinematically allowed. The lightest exotic fermion, however, remains stable. As in \cref{sec:linear_sigma_cosmology}, decays into SM particles can follow from assigning hypercharge $-1/3$ to both $P$ and $Q$; for our choice of $U(1)_X$ charges below \cref{eq:PQYukawas}, all gauge anomalies then cancel. It is then sufficient to introduce the mass mixing with the down-like quarks $m_i\overline P_L d_R^i+\mathrm{h.c.}$, which, together with the $P$--$Q$ mixing above, allows both exotic fermions to decay into SM states well before BBN.\footnote{The Higgs Yukawa interactions $\kappa_i\overline q_L^i H Q_R+\mathrm{h.c.}$ are also allowed and break no additional symmetries. They are not needed for the decays, however, so one may omit them and restrict the breaking of the fermion flavour symmetries to soft operators.}
All these interactions preserve $U(1)_{\rm PQ}$ at the classical level, as can be seen by assigning unit PQ charge to the complex scalar field component $Z_2$ and $P_R$ and leaving all other fields neutral.\footnote{Note that in this implementation the hemisphere $\mathbb Z_2$ symmetry is explicitly broken by the interactions with the SM.
The leading effect due to the soft mass mixing terms induces a bias $c_0\simeq\sum_i|m_i|^2/(2M_f^2)$ if the peanut potential saturates its natural scale. This can be very small while still allowing the exotic fermions to decay well before BBN.}
The QCD anomaly and domain wall number $N_{\rm DW}=1$ are unchanged.

Turning to $\vartheta$, a nonzero $c_0$ permits its decay into two axions, with the lifetime given in \cref{eq:s_to_2_axions_lifetime}. Note, unlike for junctions in \cref{eq:south_devoured}, $c_0 \sim 0.1$ does not affect the stability or survival of ribbons. Therefore, it is not difficult for $\vartheta$ to decay before BBN, even for the benchmark $f_a,m_\vartheta$ in \cref{sec:linear_sigma_cosmology}. However, the polar scalars decouple when the new fermions freeze out at $T\lesssim M_f$, and become non-relativistic before decaying, thus boosting the dark radiation relic $\Delta N_{\rm eff}$ in hot axions. For fixed $f_a$, increasing $m_\vartheta$ to $\gtrsim 30\, {\rm GeV}$ keeps this contribution below current bounds. Additionally, the $CP^1$ UV completion also features the vector $A$ which is $\mathbb{Z}_2$-odd. For $M_f \gg m_A>m_\vartheta+m_a$, the longitudinal $A_L$ also decouples at $T\lesssim M_f$. Consistent with $\mathbb{Z}_2$ conservation the decay $A\rightarrow \vartheta a$ occurs via
the trilinear vertex
\begin{equation}
\mathcal{L}'\supset
m_A\, \vartheta A_\mu\partial^\mu a \, ,
\label{eq:Theta_A_a_vertex}
\end{equation}
contained in the gauge-covariant kinetic term in \cref{eq:Lag_UV_CP1}, with width 
$\Gamma_A\simeq m_A^3/(192\pi v^2)$. 
After the daughter $\vartheta$ decays, this roughly doubles the final contribution to dark radiation in relativistic axions.\footnote{At this benchmark the transverse polarisations instead do not thermalise efficiently.}
Again one can raise the mass scales $m_{\vartheta,A}$ to suppress the final $\Delta N_{\rm eff}$. A preliminary numerical investigation finds $m_A > m_\vartheta \gtrsim {\rm TeV}$ to be safe at $f_a = 10^9\, {\rm GeV}$ and $c_0=0.1$.  
The `price' of increasing $m_{\vartheta,A}$ is the ribbon width $d\sim(m_Am_\vartheta)^{-1/2}$ is reduced to well below a fermi. 
The $\Delta N_{\rm eff}$ constraint is relaxed if $\vartheta$ instead decays dominantly to SM particles, which can be arranged by introducing new interactions analogous to the discussion around \cref{eq:polar_lepton_decay} and Appendix~\ref{app:polar_decay}.

Interestingly, the opposite hierarchy $m_A\ll m_\vartheta$ offers
a qualitatively different possibility. It is now the polar angle that decays through $\vartheta\to a A$,
at an unsuppressed rate
$\Gamma_\vartheta\simeq m_\vartheta^3/(64\pi v^2)$.
The vector is effectively stable, but its extremely small gauge coupling suppresses its interactions with the SM, and its small mass keeps its relic energy density small. In this part of parameter space, the main constraint comes not from BBN or dark matter but from the $A$ population, which contributes to dark radiation. A preliminary cosmological analysis at $f_a=10^9 \, {\rm GeV}$ finds a promising region around $m_\vartheta \gtrsim 30 \, {\rm GeV}$ and $m_A \lesssim 0.1\, {\rm eV}$ for $M_f=2\, {\rm TeV}$. There, the scalar decays early, dark radiation stays acceptable at $\Delta N_{\rm eff} \lesssim 0.1$, and the hot relic population is subdominant. This regime also allows much wider cosmic ribbons than the heavy-vector regime, $d\sim(m_Am_\vartheta)^{-1/2}\sim10^3$–$10^4\, {\rm fm}$.

%%%%%%%%%%%%%%%%%%%%%%%%%%%%%%%%%%%%%%%%%%%%%%%%%%%%%%%%%%%%%%%%%%%%%%%%%
\section{Summary and discussion}
\label{sec:Conclusions}
%%%%%%%%%%%%%%%%%%%%%%%%%%%%%%%%%%%%%%%%%%%%%%%%%%%%%%%%%%%%%%%%%%%%%%%%%

In this work, we initiated a bottom-up study of the embedding of the QCD axion in a larger field space of pseudo-Nambu--Goldstone bosons characterised by a non-Abelian isometry group, starting with the simplest case of an $S^2$. We believe this departure from minimality is fully justified by the qualitatively new phenomenology that emerges: most strikingly, unusual types of defects with distinctive signatures, which may open new avenues for discovery.

We showed that two species of QCD axion strings necessarily arise, distinguished by a topological charge associated with the string core rather than the far-field winding, and that their inter-species interactions necessarily probe the UV completion. There are nonetheless only two qualitatively different possibilities: the recombination of north and south strings through global monopole junctions, or their binding into a third species. We have focused on the particularly interesting case where the latter can be understood within the $S^2$ EFT, giving rise to the cosmic ribbon.

For simplicity, we considered UV completions involving elementary scalars, but composite alternatives are also possible, with the usual implications for naturalness. Here, the scalar potential of the polar angle on the $S^2$, $V_\vartheta$, is generically UV sensitive, and we have enforced the resulting natural lower bounds on $m_\vartheta$, which in turn controls the ribbon width. Composite (or supersymmetric) alternatives could instead render $V_\vartheta$ calculable in terms of parameters that softly break the underlying isometries.

For string networks featuring monopole junctions, numerical simulations are needed to determine the junction density and its impact on the scaling properties of the network. This, along with differences between north/south strings and conventional QCD axion strings ultimately impacts all relic predictions, most notably the QCD axion dark matter abundance. 

Quantitative predictions for the second class of UV completions also require further studies and numerical simulations, but one robust prediction is that cosmic ribbons survive the QCD epoch to the present day, potentially raising interesting new opportunities for discovery. We highlighted their main properties. These include an interior with $\bar\theta\simeq\pi$ whose model-dependent width can far exceed nuclear scales, leading to locally modified nuclear physics,
a dipolar axion field extending out to distances of order $m_a^{-1}$, and 
 sub-cores carrying counter-propagating fermion zero modes. We argued that the latter realise an interesting form of dipole superconductivity, supporting currents without net charge. 
 Moreover, unlike cosmic string loops, the ribbon can also carry a twist charge. An interesting open question is whether twists and/or superconductivity can stabilise small ribbon loops.
The late-time cosmic ribbon abundance,
their detailed interactions with SM matter, and their observational signatures remain largely unexplored.

Cosmic ribbons join a small but interesting class of objects featuring excited QCD axion backgrounds in the present-day Universe. Previous examples include axion quark nuggets~\cite{Zhitnitsky_2021} and axion-condensed neutron stars and white dwarfs~\cite{Hook:2017psm,Balkin:2020dsr,Balkin:2022qer,Kumamoto:2024wjd}, which rely on the presence of dense matter, often also assuming a lighter-than-usual QCD axion. In contrast, ribbons sustain a static $\mathcal{O}(1)$ axion angle in vacuum, without modifying the QCD axion mass relation. Another comparison is with
stable QCD axion stars \cite{Gorghetto:2024vnp,Visinelli:2017ooc}, which also sustain locally displaced axion backgrounds in vacuum, but with central field amplitudes of at most $a/f_a\sim f_a/M_{\rm Pl}\ll 1$.

Finally, the string bundles discussed in ref.~\cite{Lee:2025zpn} share several properties with cosmic ribbons. The model is quite different, being Abelian and featuring an additional very light ALP, whose winding charge is essential to the stability of the bundles.\footnote{During the final preparation of this manuscript ref.~\cite{Murai:2026ydh} appeared, exploring the gauged version of this construction.} Nevertheless, our discussion of the maximally displaced QCD axion background and the associated local modifications of nuclear physics should apply to those configurations as well. 

In this work we focused on the simplest $S^2$ embedding of the QCD axion, and concentrated on the spectrum of defects.
More broadly, larger non-Abelian field spaces, such as the $S^3$ implementation explored in ref.~\cite{S3Axion}, also possess a rich and novel phenomenology.

\section*{Acknowledgments}
The research of IGG is supported by the U.S.~Department of Energy grant No.~DE-SC0011637. 
JMR and RPB thank the ICTP, Trieste, and the University of Washington, Seattle, for their hospitality at several stages of this work.
We thank Ed Hardy and Giovanni Villadoro for helpful discussions.
We acknowledge AI models ChatGPT (Astra) and Claude (Fable)
 as useful interlocutors, for their assistance with most numerics, the preparation of figures, and for final review of the manuscript.
All primary ideas and calculations are our own.

\bibliography{main}

\appendix

%%%%%%%%%%%%%%%%%%%%%%%%%%%%%%%%%%%%%%%%%%%%%%%%
\section{Quasi-calculable polar potentials}
\label{app:SoftVtheta}
%%%%%%%%%%%%%%%%%%%%%%%%%%%%%%%%%%%%%%%%%%%%%%%%

A slightly more complicated structure of exotic fermion couplings to the $SO(3)$ scalar fields can give rise to polar potentials $V_\vartheta$ with a softened divergence structure. In these cases $V_\vartheta$ can become quasi-calculable, and the minimum natural polar mass is reduced. For example, introduce $SU(3)_c$ fundamentals comprising three right-handed fermions, $R_i$, transforming as a triplet of the global $SO(3)$, and three left-handed fermions $\chi$, $\chi_3$, $\chi_+$, which are $SO(3)$ singlets. Take the sole Yukawa coupling to be the $SO(3)$ invariant
\begin{equation}
    {\cal L}_Y = -y \bar \chi \Phi_i R_i+ {\rm h.c.} \, ,
\end{equation}
which we can rewrite in the basis $\Phi_{\pm} = (\Phi_1\pm i\Phi_2)/\sqrt{2}, \Phi_3$ (and similarly for the $R$-fermions). Now introduce mass terms such that the fermion mass matrix is
\begin{equation}
    {\cal L}_{\rm mass} =
    -\begin{pmatrix} \overline \chi & \overline \chi_3 & \overline \chi_+ \end{pmatrix}
    {\cal M}(\Phi)
    \begin{pmatrix} R_-\\ R_3\\ R_+ \end{pmatrix} +{\rm h.c.} \, ,
\end{equation}
with
\begin{equation}
    {\cal M}(\Phi) =
    \begin{pmatrix} y\Phi_+ & y\Phi_3 & y\Phi_- \\ 0 & M_3 & 0 \\ 0 & 0 & M_+ \end{pmatrix} \, .
\end{equation}
This structure preserves the azimuthal $U(1)_{\rm PQ}$ symmetry and leads to the correct QCD anomaly for the QCD axion direction $\varphi$, with domain wall number $N_{\rm DW}=1$. Because the mass parameters $M_{3,+}$ select particular components of the $SO(3)$ triplet $R_i$, they break $SO(3)$ explicitly but softly. The leading $\vartheta$-dependent UV sensitivity is then of the form $y^2M^2v^2F(\vartheta)\log(\Lambda_{\rm UV}/M)$. The quadratic divergence, $\sim-\Lambda_{\rm UV}^2(y^2v^2+M_3^2+M_+^2)$, is $\vartheta$-independent and only renormalises $v$. An explicit one-loop leading-log calculation gives
\begin{equation}
    \Delta V_\vartheta = {3y^2 v^2\over 4\pi^2}  \left( M_3^2-{M_+^2 \over 2} \right) \cos^2\vartheta \log{\Lambda_{\rm UV} \over M } +{\rm (finite)},
\label{eq:Vvartheta_SO3_log_term}
\end{equation}
where $M\sim M_{3,+}$ denotes the typical mass of the heavy fermions. The finite terms arising from the one-loop Coleman--Weinberg potential are straightforward to compute. For $M_+^2<2M_3^2$, the log-enhanced term favours an equatorial minimum. From \cref{eq:Vvartheta_SO3_log_term}, the natural mass of the polar angle field is
\begin{equation}
    m_\vartheta^2 \simeq {3\over 4\pi^2} y^2 \left( M_3^2-{M_+^2\over2} \right) \log{v^2\over M^2},
\end{equation}
where we have taken the UV cutoff to be $\Lambda_{\rm UV}\sim v$. Analogous constructions are also possible in the $CP^1$ UV completion of \cref{sec:CP1_UV_completion}, leading to similarly quasi-calculable polar potentials.

%%%%%%%%%%%%%%%%%%%%%%%%%%%%%%%%%%%%%%%%%%%%%%%%
\section{Junction dynamics}
\label{app:junction_dynamics}
%%%%%%%%%%%%%%%%%%%%%%%%%%%%%%%%%%%%%%%%%%%%%%%%

The evolution of the comoving junction density $n_J = R(t)/d_J$, with $R(t)$ the scale factor, may depend on several competing effects.
New junctions form when N- and S-strings intersect and recombine, although plausibly at a decreasing rate during scaling, since the string density dilutes as $H^2$. Junctions are expected to move along the string, and to collide and sometimes annihilate. Moreover, the network constantly loses string length to maintain scaling, through direct radiation and through the pinching off of sub-horizon loops. Direct radiation, insofar as it shortens junction-bearing string segments without removing junctions, would tend to increase their linear density. The effect of loop production instead depends on how democratically loops remove junctions from the network.
Ultimately, it is reasonable to expect a power-law scaling $n_J \simeq n_0 R^n$, with the power $n$ to be determined (refs.~\cite{Hindmarsh:2016dha,Hindmarsh:2018zch} suggest $n=0$ for gauged necklaces), and a coefficient $n_0$ that could be either an attractor value or UV sensitive, retaining information about the initial formation. These matters will be investigated in a separate, dedicated numerical study.

%%%%%%%%%%%%%%%%%%%%%%%%%%%%%%%%%%%%%%%%%%%%%%%%
\section{Decay of the polar scalar into SM leptons}
\label{app:polar_decay}
%%%%%%%%%%%%%%%%%%%%%%%%%%%%%%%%%%%%%%%%%%%%%%%%

As a proof of principle, we describe a setup where the polar mode $\vartheta$ can decay to SM particles, without significantly breaking the hemisphere $\mathbb{Z}_2$. 
It is the simple extension of the linear sigma model UV completion defined by \cref{eq:polar_lepton_decay}. It is easy to generalise to the $CP^1$ model.

Under the hemisphere $Z_2$, $\Phi_3\to-\Phi_3$. We take the electron family to be even, and the muon and tau families odd. The Higgs and the new vector-like charged lepton $E_{L,R}$ are even. The charged-lepton Yukawas preserve this symmetry, as do electroweak sphaleron transitions, since two lepton doublets are odd.

Integrating out $E$  from \cref{eq:polar_lepton_decay} generates $\mathcal L_{\rm eff} \supset -(\lambda_E\kappa_E/M_E)\Phi_3\bar L_eH\mu_R+\mathrm{h.c.}$ At the equatorial vacuum, the canonically normalised polar fluctuation is $\hat\vartheta\equiv v(\vartheta-\pi/2)\simeq-\Phi_3$. After electroweak symmetry breaking, its coupling to leptons is therefore $g_{\vartheta e\mu}\simeq \lambda_E \kappa_E v_{\rm EW}/(\sqrt{2}M_E)$, where $v_{\rm EW}=246$~GeV. For $m_\vartheta\gg m_\mu$, the corresponding decay width is $\Gamma_{\vartheta\to e\mu} \simeq |g_{\vartheta e\mu}|^2m_\vartheta/(8\pi)$, giving
\begin{equation}
\begin{aligned}
\tau_\vartheta\simeq{}&
8.9\times10^{-3}\,\mathrm{s}
\left(\frac{1\,\mathrm{GeV}}{m_\vartheta}\right)
\left(\frac{M_E}{2\,\mathrm{TeV}}\right)^2\\
&\times
\left(\frac{0.1}{\lambda_E}\right)^2
\left(\frac{5\times10^{-9}}{\kappa_E}\right)^2 .
\end{aligned}
\label{eq:polar_lepton_lifetime}
\end{equation}
The decay requires $m_\vartheta>m_\mu+m_e$, and can therefore occur before BBN without breaking the hemisphere $\mathbb{Z}_2$.

\emph{Radiative corrections.}
The new interactions generate a $\mathbb{Z}_2$-even contribution to the polar mass, $\delta m_\vartheta^2\sim -\kappa_E^2\Lambda_{\rm UV}^2/(4\pi^2) \simeq-0.63\,\mathrm{GeV}^2$ for $\kappa_E=5\times10^{-9}$ and $\Lambda_{\rm UV}=10^9$ GeV. The Higgs mass correction is $\delta m_H^2\sim\lambda_E^2M_E^2/(16\pi^2) \simeq(16\,\mathrm{GeV})^2$ for the reference parameters. Neither introduces an N--S bias.

\begin{figure}[t]
    \centering
    \includegraphics[width=\columnwidth]{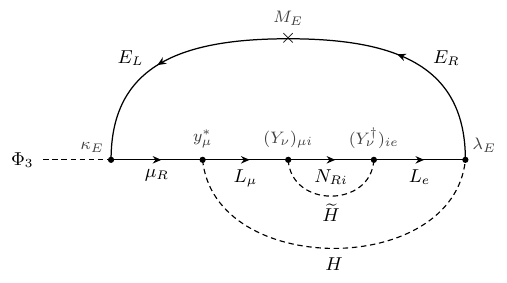}
    \caption{Schematic three-loop contribution to the $\Phi_3$ tadpole from Dirac-neutrino mixing, with a sum over right-handed neutrinos $N_{Ri}$. The flavour-changing insertion is proportional to $(Y_\nu Y_\nu^\dagger)_{\mu e}$.}
    \label{fig:phi3_tadpole}
\end{figure}

\emph{Neutrino-induced symmetry breaking.}
Realistic neutrino mixing generally breaks the family-dependent $\mathbb{Z}_2$. For Dirac neutrinos, with right-handed neutrinos $N_{Ri}$, this breaking is controlled by tiny Yukawa couplings, $Y_\nu\sim m_\nu/(v_{\rm EW}/\sqrt{2}) \sim3\times10^{-13}$. The relevant flavour spurion is $(Y_\nu Y_\nu^\dagger)_{\mu e}$, with magnitude $\lesssim10^{-26}$. A $\Phi_3$ tadpole is generated by the three-loop diagram in \cref{fig:phi3_tadpole}, involving
charged-lepton Yukawa vertices and a flavour-changing
neutrino--Higgs loop. Power counting gives
\begin{equation}
t_\Phi\sim
\frac{\lambda_E\kappa_E y_\mu M_E}
{(16\pi^2)^3}
(Y_\nu Y_\nu^\dagger)_{\mu e}
\Lambda_{\rm UV}^2,
\qquad
\Delta V=t_\Phi\Phi_3.
\label{eq:dirac_tadpole}
\end{equation}
Here $y_\mu\simeq6.1\times10^{-4}$. This estimate assumes a nonvanishing quadratic UV contribution; the diagram has not been explicitly evaluated. The induced vacuum displacement is $|c_{0,\rm ind}|\simeq |t_\Phi|/(m_\vartheta^2 f_a)$, or numerically
\begin{equation}
\begin{aligned}
|c_{0,\rm ind}|\sim{}&
1.5\times10^{-33}
\left(\frac{f_a}{10^9\,\mathrm{GeV}}\right)
\left(\frac{\Lambda_{\rm UV}}{f_a}\right)^2
\left(\frac{1\,\mathrm{GeV}}{m_\vartheta}\right)^2\\
&\times
\left(\frac{\kappa_E}{5\times10^{-9}}\right)
\left(\frac{\lambda_E}{0.1}\right)
\left(\frac{M_E}{2\,\mathrm{TeV}}\right)\\
&\times
\left(
\frac{|(Y_\nu Y_\nu^\dagger)_{\mu e}|}
{10^{-26}}
\right) \, .
\end{aligned}
\label{eq:dirac_induced_bias}
\end{equation}
This is comfortably below the bias relevant for junction sweeping in \cref{eq:south_devoured}.

For Majorana neutrinos, the Weinberg operator breaks the family $\mathbb Z_2$. Although the tadpole requires at least two insertions of this operator in the low-energy EFT, its coefficient is sensitive to UV matching. In particular, in a high-scale seesaw, $(Y_\nu Y_\nu^\dagger)_{\mu e}$ is no longer tied to the light-neutrino masses and can be much larger. The induced bias is thus less controlled than in the Dirac case.

\end{document}